\documentclass[runningheads]{llncs}
\usepackage{float}
\usepackage{tabularx}
\usepackage{algorithm}
\usepackage{algpseudocode}
\usepackage{amsmath}
\usepackage{amssymb}
\usepackage[T1]{fontenc}
\usepackage{graphicx}
\usepackage{url}
\usepackage{xcolor}
\usepackage{placeins}

\makeatletter
\renewcommand\section{\@startsection{section}{1}{\z@}%
  {-13\p@ \@plus -3\p@ \@minus -3\p@}{8\p@ \@plus 3\p@ \@minus 3\p@}%
  {\normalfont\large\bfseries\boldmath\rightskip=\z@ \@plus 8em\pretolerance=10000 }}
\renewcommand\subsection{\@startsection{subsection}{2}{\z@}%
  {-13\p@ \@plus -3\p@ \@minus -3\p@}{5\p@ \@plus 3\p@ \@minus 3\p@}%
  {\normalfont\normalsize\bfseries\boldmath\rightskip=\z@ \@plus 8em\pretolerance=10000 }}
\makeatother



\newcommand{\mosh}{\begin{tabular}[b]{@{}c@{}}\textbf{Metalign-on-}\\\textbf{Steroids}\end{tabular}}
\newcommand{\imprh}{\begin{tabular}[b]{@{}c@{}}\textbf{Improvement}\\\textbf{Ratio}\end{tabular}}

\begin{document}

\title{Metalign-on-Steroids: Scalable Database Construction and High-Throughput Taxonomic Profiling}
\titlerunning{Metalign-on-Steroids}

\author{Ritesh Yadav\inst{1} \and Nayeem Uddin Mohammed\inst{1} \and David Koslicki\inst{2} \and Serghei Mangul\inst{3} \and Alex Zelikovsky\inst{1} \and Mohammed Alser\inst{1}}
\authorrunning{R. Yadav et al.}
\institute{Department of Computer Science, Georgia State University, Atlanta, GA, USA\\
\email{\{ryadav8,muddin21\}@student.gsu.edu, alexz@gsu.edu, malser@gsu.edu}
\and Department of Computer Science and Engineering, Department of Biology, and Huck Institutes of the Life Sciences, Pennsylvania State University, University Park, PA, USA\\
\email{dmk333@psu.edu}
\and Ma{\l}opolska Centre of Biotechnology, Jagiellonian University, Krak{\'o}w, Poland\\
\email{serghei.mangul@gmail.com}}

\maketitle
\vspace{-6mm}

\begin{abstract}
Alignment based metagenomic profilers such as Metalign are accurate but slow. Building a containment MinHash database over about 200,000 reference genomes takes half a day, and profiling the high complexity CAMI sample takes more than an hour. Much of that time goes to stages that run on one core while the rest of the node waits, and the pipeline writes large temporary files on the assumption of a fast local filesystem. We present Metalign-on-Steroids, which parallelizes the two slowest parts of Metalign, building the database and profiling, and leaves the code that computes the result unchanged. The Bloom prefilter is built in shards and merged with a bitwise OR, which gives the same filter, bit for bit, as the serial builder. The taxonomy harvest and the per sample reference build run in parallel. A dispatcher splits the \texttt{minimap2} output by read across several copies of the unmodified alignment consumer, which removes the single core bottleneck in profiling. A memory aware runtime sets its concurrency from the scheduler's memory budget and keeps scratch files in RAM. On a 64 core node with 256~GB of RAM, building the 199,807 genome database takes 6 hours 48 minutes instead of 12 hours 9 minutes ($1.78\times$ faster), with 18\% lower peak memory (58.8~GB) and no swap (avoiding slow disk paging). Profiling that sample takes 34.4 minutes instead of 68.1 (about $2\times$ faster), and its slowest phase, mapping and read processing, is $3.7\times$ faster (44.9 to 12.2 minutes). On that sample, OPAL reports the same true positives as Metalign and fewer false positives (797 against 833), because a single part \texttt{minimap2} index stops reads from being counted twice.

\end{abstract}

% ===========================================================================
\section{Introduction}
\label{sec:intro}
% ===========================================================================
Metagenomics studies the genetic material of a whole microbial community, and taxonomic profiling, which finds the organisms in a sample and their relative abundances, is the first step of most metagenomic analyses~\cite{primer}. Taxonomic profilers include marker gene methods such as MetaPhlAn~4~\cite{metaphlan4}, $k$-mer classifiers such as Kraken~2~\cite{kraken2} with Bracken~\cite{bracken} for abundance, the FM index method Centrifuge~\cite{centrifuge}, and sketch methods such as Mash~\cite{mash} and sourmash~\cite{sourmash}. Alignment based profilers map reads to a selected set of reference genomes, which makes them among the most accurate profilers and also among the most expensive to run~\cite{metalign}. We accelerate Metalign~\cite{metalign} because of its results in the second CAMI challenge~\cite{cami2}. On the marine dataset of that challenge, Metalign and Bracken were the only profilers that detected viruses, and Metalign was one of six profilers with more than 80\% purity at genus or species rank. Metalign keeps the cost of alignment down in two steps. It first uses containment MinHash, through CMash~\cite{cmash} and KMC~\cite{kmc3}, to cut a reference collection of about 200,000 genomes down to the few organisms a sample could contain. It then aligns the reads to that subset with \texttt{minimap2}~\cite{minimap2} and estimates abundances from the alignments.

These two steps correspond to two phases. Building the database turns a directory of gzipped genomes into four artifacts, and it is repeated whenever the reference collection is updated. CMash sketches, 1000 hashes of 60-mers per genome, go into one HDF5 file. A marisa ternary search tree (TST)~\cite{marisa} indexes all the sketch $k$-mers, a headerless Bloom prefilter~\cite{bloom} rejects absent $k$-mers during the query, and KMC writes a binary table of the $k$-mer counts. Profiling runs two scripts. \texttt{select\_db} counts the $k$-mers in the reads with KMC, runs a CMash streaming containment query against the sketch database, keeps the organisms that pass a cutoff, and writes a reference FASTA for the sample. \texttt{map\_and\_profile} then aligns the reads to that reference with \texttt{minimap2} and turns the SAM output into abundances for each taxon.

Both phases are slow, and most of the lost time is in stages that run on one core. On a 64 core node, Metalign takes about 12 hours to build the database (Table~\ref{tab:retrain}). Sketching about 200,000 genomes is the largest single cost, but it is limited by the CPU and already runs in a process pool, so it sets a lower bound on the build time. The time we can recover lies in the serial stages. The taxonomy harvest, which maps accessions to lineages, runs on one core and takes about 2 hours 40 minutes. CMash builds the Bloom prefilter in one pass, inserting every $k$-mer into a single filter, which takes about 2 hours 36 minutes. The TST build is also serial, and has to be, because marisa-trie has no parallel builder, and merging the sketches of all genomes into one HDF5 file is a serial write to the shared filesystem. In profiling, the bottleneck is the Python loop that reads the \texttt{minimap2} output. \texttt{map\_and\_process} parses every alignment line, groups the lines by read, and adds up abundances, all on one core. On a large reference it cannot keep up with the aligner, so \texttt{minimap2} waits on a full pipe while the other cores sit idle.

Two assumptions in Metalign also break at scale. The prefilter and fusion steps write large temporary files to the default temporary directory, which under a scheduler can point to a network filesystem shared with other jobs. The second assumption concerns \texttt{minimap2}. Its default index batch size splits a large reference into several parts without warning, and each read is then reported once per part, in blocks that are not adjacent. Metalign groups alignments by consecutive read name, so it counts these copies as different reads, which adds false positives (Sec.~\ref{subsec:accuracy}). Neither problem appears with a small reference on local disk, and both matter at the scale of a 200,000 genome database. They also make Metalign hard to port. Portability has several meanings. It often means that software can be installed and rerun on another system, which packaging and containers address~\cite{packaging}. We use it in a narrower sense. A portable pipeline runs without changes on machines that differ in memory, core count and filesystem, adapts its resource use to each machine, and gives the same output on all of them.

Speed helps only if the output stays the same, because a faster profiler that reports different numbers can no longer be compared with earlier runs or with the published tool. We therefore set three requirements together. The parallel code must leave the result unchanged, the pipeline must use the cores it is given, and it must be portable in the sense above. We present Metalign-on-Steroids, which meets them with two contributions. First, we parallelize the two slowest phases of Metalign without changing the code that computes the result. The Bloom prefilter is built in shards whose bitwise OR is provably identical, bit for bit, to the filter the serial CMash builder produces, and a fan out profiler removes the single core bottleneck in alignment processing without touching the per read logic. Second, we give Metalign a memory aware runtime that sets its concurrency from the scheduler's memory budget and keeps scratch files in RAM. Building the database becomes $1.78\times$ faster with 18\% lower peak memory and no swap, profiling becomes about $2\times$ faster, and on the CAMI high sample a single part index removes double counted reads and lowers false positives from 833 to 797 (Sec.~\ref{sec:results}).

% ===========================================================================
\section{Methods}
\label{sec:method}
% ===========================================================================
We leave the code that computes Metalign's results untouched and wrap it in a parallel, memory aware harness (Figs.~\ref{fig:retraining} and~\ref{fig:profiling}). Every function in \texttt{map\_and\_profile} and \texttt{select\_db} that computes a result, from read grouping and filtering through the resolution of multimapped reads and abundance normalization to organism selection, is byte for byte the upstream Metalign and CMash code. Our changes add orchestration, keep scratch files in RAM, and change the \texttt{minimap2} index setting described in Sec.~\ref{subsec:profiling}.

\subsection{Parallel Database Construction}
\label{subsec:retraining}
\begin{figure}[tbp]
\centering
\includegraphics[width=\linewidth,keepaspectratio]{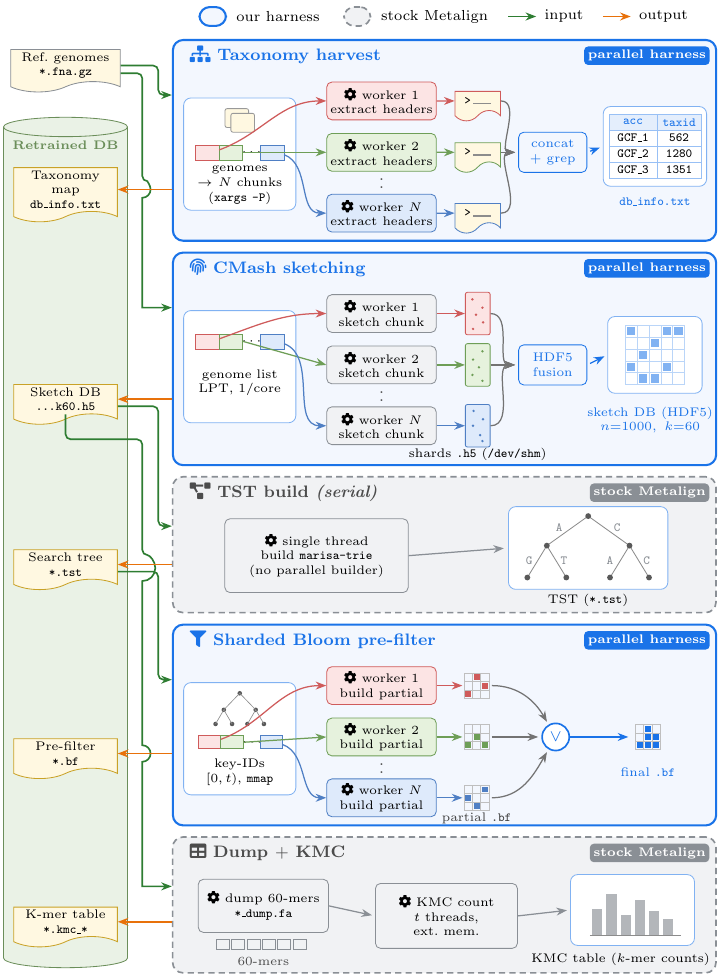}
\caption{Building the database as a parallel pipeline. Blue boxes are our harness and gray boxes are unchanged Metalign code. Green arrows are inputs read from the database and orange arrows are artifacts written back to it. The partial filters from the sharded prefilter are merged with a bitwise OR that gives the same filter, bit for bit, as the serial builder (Eq.~\eqref{eq:or}).}
\label{fig:retraining}
\end{figure}

We parallelize the stages of the database build that ran on one core, and leave sketching, which already runs in parallel, as it is (Fig.~\ref{fig:retraining}).

\noindent\textbf{Sketching and taxonomy harvest.} Sketching is limited by the CPU and already runs in parallel, so we change how it uses memory instead of how fast it runs. We split the genome list into about one chunk per core and hand out genomes longest first, so the few very large genomes are spread across workers and no worker ends up with all of them. Each worker writes its shard directly to a RAM disk (\texttt{/dev/shm}) when one is available, which keeps thousands of small HDF5 writes off the shared filesystem, and the shards are deleted as soon as fusion has read them. A memory gate also pauses a worker whenever free RAM drops below an adaptive floor. The sketches are the same set as in the serial run. We also spread the header scan of the taxonomy harvest across all cores. Each worker writes its accessions to its own file so that writes cannot interleave, and the lineage lookup against \texttt{db\_info.txt} then runs once, as before, on the same set of accessions.

\noindent\textbf{Sharded Bloom prefilter.} The serial prefilter walks every TST key and, for each of the shorter $k$-mer lengths, inserts the forward and reverse complement $k$-mer into one filter. We split this work by dividing the range of TST key IDs among the workers. Each worker memory maps the trie read only instead of loading it, so all workers share one physical copy. Each one rebuilds only its own keys and fills a full size partial filter with the same dimensions, false positive rate and hash functions as the serial builder. The final filter is the bitwise OR of the partial filters, and it is identical to the serial one. A Bloom insertion only sets bits and never clears them. With the same filter dimensions and the same deterministic MurmurHash, the bits set while inserting a union of key subsets are exactly the union of the bits set while inserting each subset on its own,
\begin{equation}
f(A \cup B) \;=\; f(A)\ \vee\ f(B)
\label{eq:or}
\end{equation}
where $\vee$ is bitwise OR. If $\{S_1,\dots,S_m\}$ partitions the key space, then $f\!\left(\bigcup_i S_i\right) = \bigvee_i f(S_i)$, so the sharded filter equals the single pass filter bit for bit. We confirmed this by comparing our filter byte by byte with the filter CMash builds. A prefilter only has to avoid false negatives, so keeping the exact bit array keeps every later step exactly the same.

\noindent\textbf{TST build, fusion and fallback.} The TST build stays serial because marisa-trie has no parallel builder. It reuses the sketch HDF5 file that is already built, and for that we disabled the leftover calls to the sketching step in the reused CMash script, so the index step cannot fail halfway. Fusing the sketches is also a serial merge. We stage it in \texttt{/dev/shm} when it fits and then move the result to disk in one sequential copy. If the parallel build does not fit in memory, the harness falls back to fewer shards and finally to the serial CMash builder, so every path gives the same output.

\subsection{Parallel Taxonomic Profiling}
\label{subsec:profiling}
\begin{figure}[tbp]
\centering
\includegraphics[width=\linewidth,keepaspectratio]{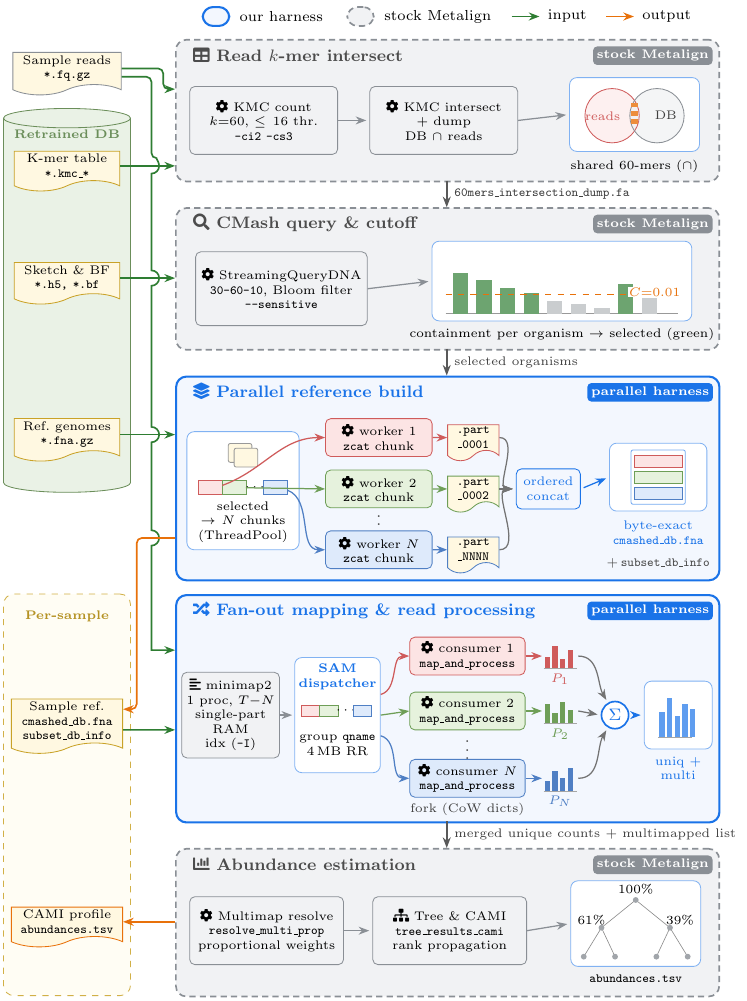}
\caption{Profiling as a fan out pipeline. One \texttt{minimap2} process feeds a dispatcher that hands whole reads to $N$ \texttt{map\_and\_process} workers, whose partial results are merged exactly. Colors are as in Fig.~\ref{fig:retraining}.}
\label{fig:profiling}
\end{figure}

We parallelize the two serial stages of profiling, the reference build and the alignment consumer, and leave the KMC count and the containment query as they are (Fig.~\ref{fig:profiling}).

\noindent\textbf{Reference build.} Metalign builds the reference by decompressing the selected genomes one at a time, with one \texttt{zcat} per organism read from the shared filesystem. We decompress them in parallel across worker threads, each writing its own shard, and then concatenate the shards in the original organism order. The reference FASTA is therefore identical to the one Metalign builds, byte for byte, so nothing downstream can differ.

\noindent\textbf{Fan out consumer.} The bottleneck is the consumer that runs on one thread (Sec.~\ref{sec:intro}), so we parallelize the consumer and leave the aligner as it is. One \texttt{minimap2} process maps against the reference directly, keeps its index in RAM and uses most of the cores, and the remaining cores run the consumers. We do not build a shared index in advance, because with one mapper it saves nothing, and writing and rereading the large index stalls on a busy filesystem. A small dispatcher reads the SAM lines from \texttt{minimap2}, groups them by read name, and hands whole reads in turn to $N$ worker processes, each running the unmodified \texttt{map\_and\_process} on its share. This is safe for two reasons. Alignment decisions for short reads are independent from read to read, and the single part index described below makes \texttt{minimap2} report all alignments of a read in one block, so every worker sees complete reads. The partial results are then merged exactly. Unique read and base counts are added, the lists of multimapped reads are concatenated, the global unmapped fraction is recomputed from the summed totals, and the proportional resolution of multimapped reads runs once over the merged data, as the serial consumer would do. Tested against the serial path on synthetic SAM streams, the merge returns the same taxa, and the abundances differ only by the floating point and thread nondeterminism the pipeline already has, of order $O(1/\text{reads})$. On any error, or when memory is too tight, the run falls back to the serial consumer.

\noindent\textbf{Single part index.} One flag change affects correctness and has nothing to do with parallelism. We force a single part \texttt{minimap2} index sized to the reference, which removes the double counting from split indexes described in Sec.~\ref{sec:intro}. For small or default databases the flag changes nothing, and for a large custom database it is the only source of the accuracy difference we report (Sec.~\ref{subsec:accuracy}). Every other flag matches Metalign.

\subsection{Memory Aware Resource Management}
\label{subsec:runtime}
To be portable in the sense of Sec.~\ref{sec:intro}, the same code has to run safely on a small machine and still make full use of a 256~GB node, without any manual configuration.

\noindent\textbf{Budget and scratch.} The runtime reads its memory budget from the scheduler (\texttt{SLURM\_MEM\_PER\_NODE}), from the cgroup and from \texttt{/proc/meminfo}, and takes the smallest of the three instead of the physical RAM of the node. It therefore respects a container limit or a \texttt{-{}-mem} request that the free memory of the node does not show, and it does not overcommit. It also keeps scratch files in RAM. Each prefilter shard memory maps its Bloom filter to its scratch directory, and a mapping backed by disk is slow under the random bit writes of the filter, while \texttt{/dev/shm} is memory. The runtime therefore limits the number of full size shards that run at once to what the budget and the RAM disk can hold,
\begin{equation}
N_{\text{shards}} \;=\; \min\!\Big(\, c,\ \big\lfloor \beta\,B / s \big\rfloor,\ \big\lfloor M_{\text{shm}} / (1.3\,s) \big\rfloor \,\Big)
\label{eq:shards}
\end{equation}
where $c$ is the core count, $B$ the detected budget, $s$ the size of one shard filter, $M_{\text{shm}}$ the free space on the RAM disk, and $\beta\!\approx\!0.7$ a safety fraction. The budget term prevents overcommitting, and the RAM disk term keeps the filters off a network \texttt{/tmp}.

\noindent\textbf{Adapting to the machine.} Equation~\eqref{eq:shards} is what makes the runtime portable. Nothing in it is set by hand, so on a machine with a smaller budget the same code runs fewer shards, and if \texttt{/dev/shm} cannot hold even one partial filter it writes the shards to disk instead of failing. The same budget sets the number of profiling consumers, which drops to one when the index alone nearly fills the budget. To keep the budget for real work, the runtime also avoids copies. Besides the memory mapped TST and the single \texttt{minimap2} index held in RAM, the reference genomes are reached through a symlink instead of being copied, and the large accession and taxonomy dictionaries reach the profiling workers through a copy on write fork instead of a pickled copy for each worker.

% ===========================================================================
\FloatBarrier
\section{Results}
\label{sec:results}
% ===========================================================================
\subsection{Experimental Setup}
\label{subsec:setup}
We build the database from the reference collection of Metalign, 199,807 bacterial, archaeal and viral genomes that take about 238~GB gzipped. For profiling we use the high and low complexity samples of the first CAMI challenge~\cite{cami1}, with 99,811,870 and 99,796,358 reads and an insert size of 270, each with its published gold standard profile. All runs use one Linux HPC node with 64 cores, 256~GB of RAM, a BeeGFS parallel \texttt{/scratch} filesystem and Slurm. The software is Python~3.8, \texttt{minimap2}~2.28, KMC~3.2.4, CMash~0.5.2, khmer~3.0.0a3, marisa-trie~1.2.0, and hydra~2.5 for the Bloom filters.

The baseline is Metalign (\texttt{nlapier2/Metalign}) on the same node, given all 64 cores and run with its default parallelism, so every speedup we report compares two runs on the same machine with the same resources. We measure wall time overall and per stage from timestamped stage markers, peak resident memory from \texttt{/usr/bin/time -v}, and profiling accuracy with OPAL~1.0.13~\cite{opal} against the CAMI gold standard, as true positives, false positives, false negatives, purity, completeness and F1.

\subsection{Database Construction Performance}
\label{subsec:retrain_results}
Building the full database of 199,807 genomes takes 6 hours 48 minutes with Metalign-on-Steroids instead of 12 hours 9 minutes with Metalign, a $1.78\times$ speedup (Table~\ref{tab:retrain}). Peak memory is 58.8~GB, 18\% below the 71.7~GB of Metalign, with no swap.

\begin{table}[tbp]
\centering
\caption{Building the full database, per stage, on one HPC node with 256~GB of RAM, with both tools given all 64 cores. Times are in minutes unless noted. Improvement ratio is the Metalign value divided by the Metalign-on-Steroids value, so values above 1 favor Metalign-on-Steroids.}
\label{tab:retrain}
\small
\setlength{\tabcolsep}{4pt}
\resizebox{\textwidth}{!}{%
\begin{tabular}{|l|r|r|r|}
\hline
\textbf{Stage} & \textbf{Metalign} & \mosh & \imprh \\ \hline
Stage input scan                      & 33.3 & 2.4 & $13.9\times$ \\ \hline
Taxonomy harvest                      & 160.1 & 6.8 & $23.5\times$ \\ \hline
CMash core (sketch + fusion + TST)    & 369.6 & 382.6 & $0.97\times$ \\ \hline
Bloom prefilter                       & 155.6 & 10.8 & $14.4\times$ \\ \hline
Dump + KMC                            & 10.3 & 5.7 & $1.8\times$ \\ \hline
\textbf{Total wall time}              & \textbf{729.1 (12.15\,h)} & \textbf{408.5 (6.81\,h)} & \textbf{$1.78\times$} \\ \hline
Peak RSS                              & 71.7~GB & 58.8~GB & $1.22\times$ \\ \hline
\end{tabular}}
\end{table}

Almost all of the 320.6 minutes saved come from stages that ran on one core in Metalign (Table~\ref{tab:retrain}). The taxonomy harvest saves 153.3 minutes ($23.5\times$) and the Bloom prefilter saves 144.8 minutes ($14.4\times$), which together are 93\% of the saving. The stage input scan adds 30.9 minutes ($13.9\times$) and the dump and KMC step adds 4.6 minutes ($1.8\times$). The CMash core, which covers sketching, fusion and the TST build, is 13.0 minutes slower ($0.97\times$) and gives back 4\% of the gain.

We do not speed up sketching (Sec.~\ref{subsec:retraining}), and its new sharding saves memory instead of time, because the shards on the RAM disk are freed right after fusion. The one serial step we cannot remove is the TST build, which takes 49 minutes. The runtime sized itself from the budget it detected, and on this node it chose 18 prefilter shards in RAM from Eq.~\eqref{eq:shards}, with nothing set by hand.

\subsection{Profiling Performance}
\label{subsec:prof_results}
With the fan out consumer, profiling is limited by \texttt{minimap2} instead of by the consumer that reads its output (Sec.~\ref{subsec:profiling}). Table~\ref{tab:profiling} gives the time of each phase on both CAMI samples, with an improvement ratio for each. End to end, profiling is $1.98\times$ faster on the high complexity sample and $2.04\times$ faster on the low one.

\begin{table}[tbp]
\centering
\caption{Profiling wall time per phase in minutes on the CAMI high and low complexity samples, with improvement ratios defined as in Table~\ref{tab:retrain}.}
\label{tab:profiling}
\setlength{\tabcolsep}{4pt}
\resizebox{\textwidth}{!}{%
\begin{tabular}{|l|r|r|r|r|r|r|}
\hline
 & \multicolumn{3}{c|}{\textbf{CAMI high}} & \multicolumn{3}{c|}{\textbf{CAMI low}} \\ \cline{2-7}
\textbf{Phase} & \textbf{Metalign} & \mosh & \imprh & \textbf{Metalign} & \mosh & \imprh \\ \hline
KMC on reads & 2.8  & 2.8  & $1.00\times$ & 3.0  & 2.7  & $1.11\times$ \\ \hline
CMash query + cutoff & 9.4  & 12.3 & $0.76\times$ & 9.5  & 12.3 & $0.77\times$ \\ \hline
Reference build                   & 6.5  & 3.3  & $1.97\times$ & 1.2  & 0.3  & $4.00\times$ \\ \hline
Mapping + read processing& 44.9 & 12.2 & $3.68\times$ & 44.4 & 11.5 & $3.86\times$ \\ \hline
Abundance estimation              & 3.7  & 2.8  & $1.32\times$ & 2.9  & 2.5  & $1.16\times$ \\ \hline
\textbf{Total wall time}          & \textbf{68.1} & \textbf{34.4} & \textbf{$1.98\times$} & \textbf{61.7} & \textbf{30.3} & \textbf{$2.04\times$} \\ \hline
Peak RSS (GB)                     & 58.1 & 58.5 & $0.99\times$ & 38.8 & 38.8 & $1.00\times$ \\ \hline
\end{tabular}}
\end{table}

Almost all of the gain comes from the mapping and read processing phase, which the consumer on one core held back. It is $3.7\times$ faster on the high sample and $3.9\times$ faster on the low one, saves 32.7 and 32.9 minutes, and now takes about as long as the mapping itself. The parallel reference build is $2.0\times$ and $4.0\times$ faster and saves another 3.2 and 0.9 minutes, and abundance estimation saves 0.9 and 0.4 minutes. The CMash containment query works against these gains. Its code is the same in both pipelines, but it took 12.3 minutes in our runs against 9.4 and 9.5 minutes in the Metalign runs ($0.76\times$ and $0.77\times$), which costs about 3 minutes per sample.

\subsection{Profiling Accuracy}
\label{subsec:accuracy}
Table~\ref{tab:opal} gives the OPAL metrics at species level. On the high complexity sample Metalign-on-Steroids is better than or equal to Metalign on every metric. The true positives stay at 151 and the false positives fall from 833 to 797, which raises purity and F1. This comes from the single part index, which removes the double counting described in Sec.~\ref{sec:intro}, and not from the parallel code.

\begin{table}[tbp]
\centering
\caption{OPAL accuracy at species level against the CAMI gold standards. Higher is better for true positives, completeness, purity and F1, and lower is better for false positives and false negatives. Bold marks the better value within each dataset, and both values when they tie.}
\label{tab:opal}
\setlength{\tabcolsep}{4pt}
\resizebox{\textwidth}{!}{%
\begin{tabular}{|l|r|r|r|r|}
\hline
 & \multicolumn{2}{c|}{\textbf{CAMI high}} & \multicolumn{2}{c|}{\textbf{CAMI low}} \\ \cline{2-5}
\textbf{Metric} & \textbf{Metalign} & \mosh & \textbf{Metalign} & \mosh \\ \hline
True positives        & \textbf{151}   & \textbf{151}   & \textbf{19}    & \textbf{19}    \\ \hline
False positives       & 833            & \textbf{797}   & \textbf{96}    & \textbf{96}    \\ \hline
False negatives       & \textbf{90}    & \textbf{90}    & \textbf{4}     & \textbf{4}     \\ \hline
Completeness (recall) & \textbf{0.627} & \textbf{0.627} & \textbf{0.826} & \textbf{0.826} \\ \hline
Purity (precision)    & 0.153          & \textbf{0.159} & \textbf{0.165} & \textbf{0.165} \\ \hline
F1 score              & 0.247          & \textbf{0.254} & \textbf{0.275} & \textbf{0.275} \\ \hline
\end{tabular}}
\end{table}

On the low complexity sample the two tools tie on every metric, because that reference is small enough for \texttt{minimap2} to build a single part index already. On this sample the parallel code is the only difference between the two pipelines, so the identical result shows that it leaves the output unchanged.

% ===========================================================================
\section{Conclusion}
\label{sec:conclusion}
% ===========================================================================
Metalign-on-Steroids parallelizes the two slowest phases of Metalign without changing the code that computes its results. Building the database of about 200,000 genomes is $1.78\times$ faster (12.2 to 6.8 hours) with 18\% lower peak memory and no swap. Profiling is about $2\times$ faster and is now limited by \texttt{minimap2} itself, and a single part \texttt{minimap2} index lowers the false positives on the CAMI high complexity sample. The sharded Bloom filter, the fan out consumer and the scratch space kept in RAM do not depend on Metalign, so other pipelines with the same serial stages could adopt them. Most of the remaining time now goes to sketching and to the CMash query. The code is available at \url{https://github.com/ALSER-Lab/Metalign-On-Steroids}.

\begin{credits}
\subsubsection{\ackname}
M.A. acknowledges funding support from Georgia State University (GSU), comprising a startup fund jointly provided by the Department of Computer Science and the College of Arts and Sciences, and a Faculty Internal Grant (FIG). M.A. also acknowledges two industrial gifts from Advanced Micro Devices (AMD), Inc. We acknowledge the AMD University Program's AI \& HPC Cluster for providing the computational resources used to develop this work. We acknowledge the Georgia State University (GSU) Arctic computing cluster for providing the computational resources used to develop this work.

\subsubsection{\discintname}
The authors have no competing interests to declare that are relevant to the content of this article.
\end{credits}

\bibliographystyle{splncs04}
\bibliography{refs}

\end{document}